\documentclass[11pt,a4paper]{article}

\usepackage[T1]{fontenc}
\usepackage[utf8]{inputenc}
\usepackage{lmodern}
\usepackage[margin=2.5cm]{geometry}
\usepackage{amsmath,amssymb}
\usepackage{graphicx}
\usepackage{bm}
\usepackage{siunitx}
\usepackage[numbers,sort&compress]{natbib}
\usepackage[labelfont=bf,font=small]{caption}
\usepackage{authblk}
\usepackage{microtype}
\usepackage[hidelinks]{hyperref}

\title{Reprogrammable spin-wave filtering via S-state/vortex switching in a YIG/CoFeB nanodisk magnonic crystal}

\author[1]{Junyoung~Hyun}
\author[2,3,4]{Krzysztof~Szulc}
\author[3,5]{Mateusz~Zelent}
\author[1]{Luk\'a\v{s}~Flaj\v{s}man}
\author[3]{Maciej~Krawczyk}
\author[6]{Aswani~Gopakumar}
\author[6]{Carsten~Dubs}
\author[3,*]{Pawe\l{}~Gruszecki}
\author[1,*]{Sebastiaan~van~Dijken}

\affil[1]{Department of Applied Physics, Aalto University School of Science, P.O. Box 15100, FI-00076 Aalto, Finland}
\affil[2]{Institute of Molecular Physics, Polish Academy of Sciences, 60-179 Pozna\'n, Poland}
\affil[3]{ISQI, Faculty of Physics and Astronomy, Adam Mickiewicz University, 61-614 Pozna\'n, Poland}
\affil[4]{CEITEC BUT, Brno University of Technology, 612 00 Brno, Czechia}
\affil[5]{Fachbereich Physik and Landesforschungszentrum OPTIMAS, Rheinland-Pf\"alzische Technische Universit\"at Kaiserslautern-Landau, D-67663 Kaiserslautern, Germany}
\affil[6]{INNOVENT e.V. Technologieentwicklung, 07745 Jena, Germany}
\affil[*]{Corresponding authors: \href{mailto:gruszecki@amu.edu.pl}{gruszecki@amu.edu.pl}, \href{mailto:sebastiaan.van.dijken@aalto.fi}{sebastiaan.van.dijken@aalto.fi}}

\date{}

\begin{document}

\maketitle

\begin{abstract}
Magnonic crystals whose band structure can be rewritten without changing their geometry are key building blocks for reprogrammable spin-wave circuits. Here, we show that the magnetic texture of CoFeB nanodisks dipolarly coupled to a 63-nm-thick yttrium iron garnet (YIG) film provides such a control parameter. Owing to hysteretic magnetization reversal, the nanodisks can be prepared in either an S state or a vortex state at the same bias field, and the selected state is retained as long as the field is held constant. Micromagnetic simulations show that, at \SI{36}{mT}, the S state imprints a stray-field landscape onto the YIG film whose out-of-plane component is about nine times stronger than that of the vortex state, switching the magnonic crystal between a strongly and a weakly modulated regime. Broadband spin-wave spectroscopy reveals that this texture switching reconfigures the transmission gaps arising from hybridization between the fundamental magnonic-crystal mode and in-plane transverse standing modes. At \SI{36}{mT}, the two states produce complementary transmission spectra, in which the passbands of one state coincide with the stop bands of the other, with an amplitude contrast close to one order of magnitude at 2.73 and \SI{2.84}{GHz}. Super-Nyquist sampling magneto-optical Kerr effect microscopy directly visualizes this state-selective filtering, and band-structure calculations relate it to magnetic-texture-dependent mode hybridization. These results establish the internal spin texture of dipolarly coupled nanomagnets as a degree of freedom for programming spin-wave transport in low-damping magnonic films.
\end{abstract}

Spin waves enable charge-free, wave-based signal processing with low Joule heating, which makes magnonics a candidate technology for beyond-CMOS and neuromorphic computing~\cite{Chumak_2022,Pirro_2021,Han_2024,Papp_2021,Wang_2021,Fripp_2023,Lutsenko_2026,Breitbach_2026} and for compact, frequency-agile radio-frequency (RF) components~\cite{Devitt_2026,Levchenko_2026}. Magnonic crystals, i.e., magnetic metamaterials with periodically modulated properties, shape spin-wave transport through allowed and forbidden frequency bands~\cite{Nikitov2001,Kruglyak2010,Krawczyk_2014,Chumak_2017}. The modulation has been realized with etched grooves~\cite{Chumak2008groove,Qin_2018}, width-modulated waveguides~\cite{Chumak2009APL,Ciubotaru_2012,Frey_2020}, antidot lattices~\cite{Neusser_2011,Schwarze_2012,Levchenko_2025}, dipolarly coupled nanomagnets~\cite{Adeyeye_2011,Han_2013}, and spatially varying stray fields~\cite{Chaudhuri_2022,Hyun_2026}. Most of these crystals, however, have a band structure that is fixed once fabricated. Reconfigurability has therefore been pursued with optical excitation~\cite{Vogel_2015,Kuznetsov_2025}, current-induced Oersted fields~\cite{Chumak_2009,Chumak_2010}, and switching of bistable magnetic elements~\cite{Topp2010,Haldar_2016,Szulc_2022}.

Non-collinear spin textures, such as domain walls, vortices, and skyrmions, offer additional means of spin-wave control~\cite{Yu_2021,Petti_2022,Wagner_2016}. In arrays of interacting nanomagnets, switching between macrospin and vortex textures produces distinct resonance spectra with reconfigurable mode hybridization~\cite{Gartside_2021,Gartside_2022}. There, however, the spin-wave modes reside in the metallic nanomagnets themselves, which limits their propagation. An alternative approach separates the two functions: a continuous low-damping film carries the spin waves, while nanomagnets on top define the magnonic landscape through static and dynamic dipolar coupling~\cite{Szulc_2022,Chaudhuri_2022,Qin_2021FP,Lutsenko_2025,Hyun_2026}. For example, switching CoFeB nanostripes on yttrium iron garnet (YIG) between parallel and antiparallel states programs the phase of transmitted spin waves~\cite{Lutsenko_2025}.

In a previous study~\cite{Hyun_2026}, we showed that the transmission gaps of YIG/CoFeB nanodisk magnonic crystals do not originate from Bragg scattering along the propagation direction. Instead, they arise from hybridization between the fundamental magnonic-crystal mode and in-plane transverse standing (IPTS) modes, i.e., modes that propagate along the fundamental mode but form a standing pattern perpendicular to it, with a transverse wavevector equal to a multiple of the reciprocal lattice vector $G_y=2\pi/p$. That work, in which the nanodisks were always in the vortex state, established how the gaps depend on lattice geometry and identified the static stray field and the dynamic dipolar coupling as determinants of the hybridization strength.

Here, we show that the internal spin texture of the nanodisks is itself a control parameter, at fixed geometry and fixed bias field. Exploiting hysteretic reversal, we prepare the CoFeB nanodisks in either an S state or a vortex state at the same field. The two textures imprint stray-field landscapes onto the YIG film that differ in strength by nearly an order of magnitude. Using propagating spin-wave spectroscopy and super-Nyquist sampling magneto-optical Kerr effect (SNS-MOKE) microscopy, we demonstrate that texture switching reconfigures the hybridization gaps and, at \SI{36}{mT}, produces complementary transmission spectra, in which the passbands of one state coincide with the stop bands of the other. Compared with Ref.~\citenum{Hyun_2026}, the novelty is threefold: (i) the control parameter is the nanodisk texture rather than the lattice geometry; (ii) two band structures are accessible at an identical bias field, selected only by the magnetic history; and (iii) texture switching moves the magnonic crystal between a weakly and a strongly modulated regime.

\begin{figure}[ht]
\centering
\includegraphics[width=\textwidth]{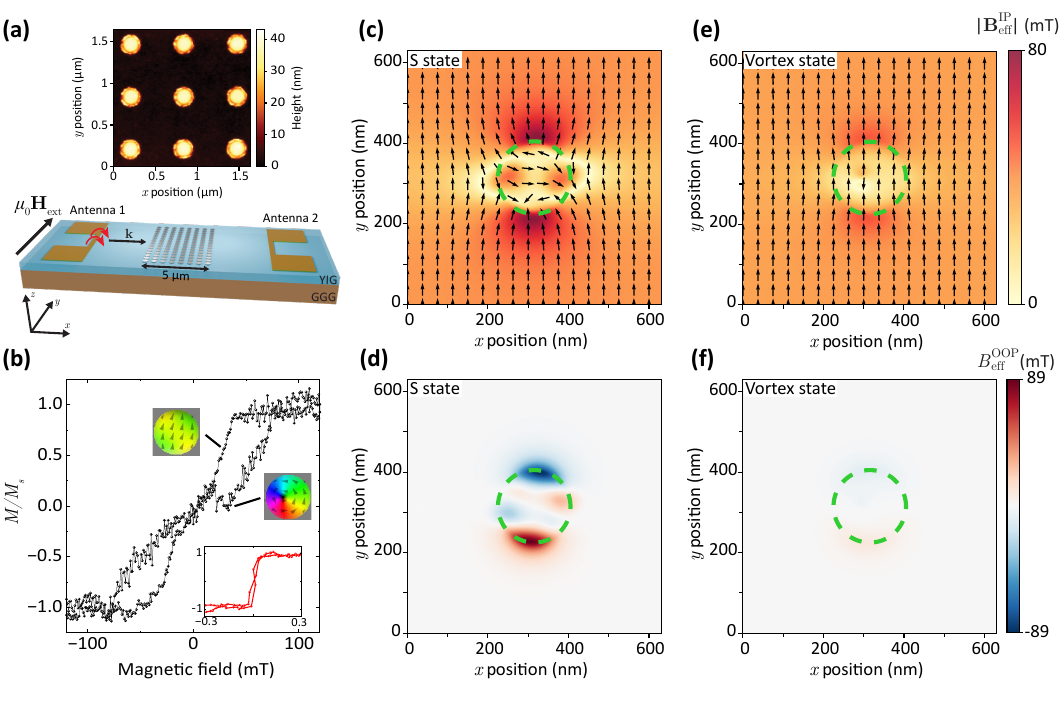}
\caption{\label{fig:fig1}Device geometry, texture bistability, and stray-field imprint. (a) Schematic of the device. Spin waves with wavevector $\mathbf{k}\parallel x$ are excited by antenna~1, traverse the \SI{5}{\micro m}-wide CoFeB nanodisk array on the 63-nm-thick YIG film, and are detected by antenna~2. The bias field $\mu_0\mathbf{H}_\mathrm{ext}\parallel y$ defines the Damon--Eshbach geometry. Inset: AFM image of the array ($d=\SI{180}{nm}$, $p=\SI{630}{nm}$). (b) MOKE hysteresis loop of the nanodisk array after subtraction of the YIG contribution (inset). Simulated nanodisks illustrate the formation of S and vortex states at \SI{36}{mT} during downward and upward field sweeps. (c),(e) Simulated in-plane and (d),(f) out-of-plane effective field in the YIG film at \SI{36}{mT} for nanodisks in the S state (c),(d) and the vortex state (e),(f). Color encodes the field magnitude and arrows the in-plane field direction. The peak out-of-plane field is about \SI{89}{mT} for the S state and \SI{10}{mT} for the vortex state. Green dashed circles mark the nanodisk perimeter.}
\end{figure}

A 63-nm-thick YIG film was grown on a (111)-oriented gadolinium gallium garnet substrate by liquid phase epitaxy~\cite{Dubs_2017,Dubs_2020}. CoFeB nanodisks and microwave antennas were defined by electron-beam lithography and lift-off. For the nanodisks, a Ta(\SI{3}{nm})/Ta$_2$O$_5$(\SI{1}{nm})/CoFeB(\SI{34}{nm})/Ta(\SI{3}{nm}) multilayer was sputtered; the \SI{4}{nm} spacer suppresses interlayer exchange, so that CoFeB and YIG couple only via dipolar fields~\cite{Hyun_2026}. Atomic force microscopy (AFM) yielded a disk diameter $d=\SI{180}{nm}$ and an array period $p=\SI{630}{nm}$. The array extends \SI{5}{\micro m} along the propagation direction ($x$), is longer than the antennas along $y$, and is centered between two Ti(\SI{3}{nm})/Au(\SI{120}{nm}) antennas that are \SI{500}{nm} wide and \SI{150}{\micro m} apart [Fig.~\ref{fig:fig1}(a)]. Hysteresis loops were measured by wide-field longitudinal MOKE microscopy in fields up to $\pm\SI{120}{mT}$. Spin-wave transmission ($S_{21}$) was measured in the Damon--Eshbach geometry ($\mu_0 H_\mathrm{ext}\parallel y$) using a two-port vector network analyzer at \SI{-20}{dBm} to ensure linear excitation. To select the nanodisk state, the field was set to \SI{200}{mT} and decreased (downward sweep) or set to \SI{0}{mT} and increased (upward sweep), while $S_{21}$ was recorded between 0 and \SI{60}{mT}. Spin waves were imaged by SNS-MOKE microscopy~\cite{Dreyer_2022,Qin_2021FP}, in which an \SI{80}{MHz} femtosecond laser ($\lambda=\SI{515}{nm}$) down-converts the magnetization dynamics to an intermediate frequency, providing phase-resolved detection of the out-of-plane dynamic magnetization via polar MOKE. Two-dimensional maps were obtained by raster-scanning the sample, using lithographic markers for alignment.

Static magnetization configurations and effective fields were computed with MuMax3~\cite{mumax} for a single $630\times\SI{630}{nm^2}$ unit cell with in-plane periodic boundary conditions and $2.5\times2.5\times\SI{2.1}{nm^3}$ cells, sweeping the field from 200 to \SI{-200}{mT}. Transmission spectra were simulated with AMUmax~\cite{amumax} using $17640\times126\times26$ cells of $5\times5\times\SI{4.2}{nm^3}$, absorbing boundaries along $x$, and periodic boundaries along $y$ to mimic an infinitely long array. After initializing the S or vortex state at \SI{36}{mT}, spin waves were excited in a \SI{6}{\micro m}-wide region located \SI{13}{\micro m} in front of the array by a field with a sinc time dependence (amplitude \SI{50}{\micro T}, cutoff frequency \SI{5}{GHz}). Transmission spectra were obtained from the Fourier transform of $m_x$ in the YIG layer behind the array, summed along $y$ and averaged over \SI{20}{nm} along $x$. Dispersion relations were calculated for a single unit cell using our finite-element implementation in COMSOL Multiphysics~\cite{Szulc_2025}, neglecting antenna excitation and the surrounding bare film. The equilibrium magnetization was first obtained by integrating the full Landau--Lifshitz--Gilbert equation, coupled to the magnetostatic equation, for \SI{1}{\micro s} with enhanced damping ($\alpha=0.5$). The coupled equations were then linearized about this equilibrium, and the eigenvalue problem was solved for each $k_x$ with Bloch boundary conditions along $x$. For YIG, we used $M_{\rm s}=\SI{151.1}{kA/m}$ and $\alpha=0.0006$, determined by FMR spectroscopy and SNS-MOKE microscopy, and $A_{\rm ex}=\SI{4.2}{pJ/m}$, obtained by fitting simulations to experimental data. For CoFeB, we used $M_{\rm s}=\SI{1150}{kA/m}$, $A_{\rm ex}=\SI{16}{pJ/m}$, and $\alpha=0.005$~\cite{Liu_2011,Mouhoub_2023}. As inferred from AFM, the simulated nanodisks have a slightly rounded top.

Figure~\ref{fig:fig1}(b) shows the hysteresis loop of the nanodisk array, which follows the reversal sequence characteristic of soft magnetic disks~\cite{Cowburn_1999,Guslienko_2001,Scholz_2003}. On decreasing the field from saturation, the magnetization relaxes into an S state at about \SI{40}{mT}, in which the edge magnetization bends while a large net moment is preserved. A vortex nucleates at about \SI{18}{mT}, and at remanence its core sits at the disk center, where flux closure yields nearly zero net moment. When the field is increased again, the core is displaced perpendicular to the field until the vortex is annihilated at about \SI{80}{mT}. Between nucleation and annihilation, the texture is set by the field history: the disks remain in the S (or quasi-uniform) state on the downward sweep and in the vortex state on the upward sweep. Both configurations can thus be prepared at an identical field and are retained while the field is constant. Compared with the 50-nm-thick disks of Ref.~\citenum{Hyun_2026}, the 33-nm-thick disks used here have lower characteristic fields, which places this bistability window within the field range of efficient spin-wave transmission in YIG.

The two textures imprint markedly different effective fields onto the YIG film [Figs.~\ref{fig:fig1}(c)--(f)]. In the S state, the large uncompensated moment acts like a bar magnet: it enhances the in-plane field near the disk poles (up to about \SI{80}{mT} at an applied \SI{36}{mT}), opposes the bias field beneath the disk, and nearly cancels it at the lateral flanks. Beneath the disk, the residual field is rotated by about \ang{90} toward $x$, implying a strongly non-collinear YIG magnetization. The out-of-plane field reaches $\pm\SI{89}{mT}$ near the disk edges. In the vortex state, flux closure leaves only a small uncompensated moment from the displaced core. The field landscape has the same dipolar topology but a much smaller amplitude: the in-plane field beneath the disk remains aligned with the bias, and the out-of-plane field is limited to about $\pm\SI{10}{mT}$. Texture switching therefore changes the depth of the periodic field acting on the YIG film by nearly an order of magnitude, without any change in geometry or applied field. Because the vortex additionally supports gyrotropic and azimuthal modes that are absent in the S state, the dynamic dipolar coupling, which substantially enhances the hybridization gaps~\cite{Hyun_2026}, is reconfigured as well.

\begin{figure}[ht]
\centering
\includegraphics[width=\textwidth]{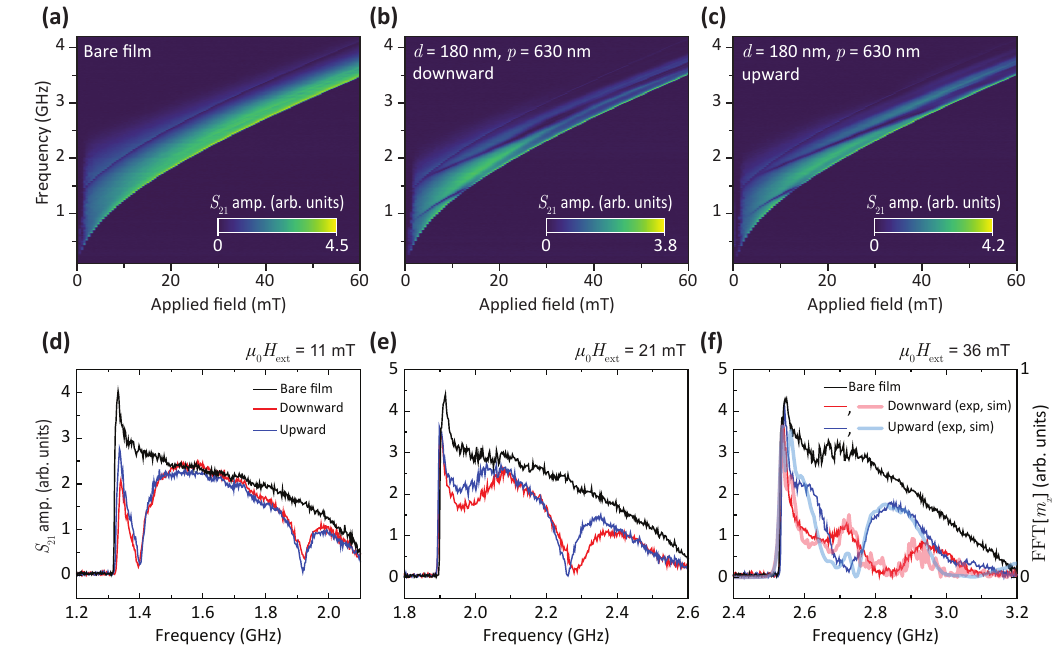}
\caption{\label{fig:fig2}History-dependent spin-wave transmission. (a)--(c) $S_{21}$ amplitude versus frequency and applied field for (a) the bare YIG film and for the film with the nanodisk array measured on (b) the downward sweep from saturation, which stabilizes the S state above the vortex-nucleation field, and (c) the upward sweep from remanence, which preserves the vortex state. (d)--(f) Spectra at (d) \SI{11}{mT}, where both sweeps yield the vortex state; (e) \SI{21}{mT}, where the downward branch contains a mixture of S-state and vortex-state disks; and (f) \SI{36}{mT}, where the S state (red) and vortex state (blue) produce complementary spectra. Thick semi-transparent lines in (f) are simulated spectra. Black lines show the bare film.}
\end{figure}

Figure~\ref{fig:fig2} shows how this imprint controls spin-wave transport. For the bare film [Fig.~\ref{fig:fig2}(a)], transmission sets in at the ferromagnetic resonance (FMR) frequency and decreases toward higher frequencies; the weak dip parallel to the FMR branch reflects the reduced antenna efficiency between its first- and second-order wavevector lobes~\cite{Qin_ant_2018}. With the nanodisk array [Figs.~\ref{fig:fig2}(b) and \ref{fig:fig2}(c)], pronounced gaps appear that shift upward with field and originate from hybridization between the fundamental magnonic-crystal mode and IPTS modes~\cite{Hyun_2026}. The downward and upward maps are nearly identical at low fields but diverge at intermediate fields, a first indication that the nanodisk texture, rather than the applied field alone, determines the band structure.

At \SI{11}{mT}, below the nucleation field, the disks are in the vortex state on both branches, and the spectra coincide, including gaps near 1.40 and \SI{1.92}{GHz} [Fig.~\ref{fig:fig2}(d)]. At \SI{21}{mT}, the gaps differ slightly [Fig.~\ref{fig:fig2}(e)]. Here, thermally activated nucleation~\cite{Roy_2004} and lithographic variations in disk shape produce a mixed population on the downward branch, whose spectrum interpolates between those of the two pure textures. At \SI{36}{mT}, where the downward and upward branches stabilize the S and vortex states, respectively, the spectra become complementary [Fig.~\ref{fig:fig2}(f)]. The vortex state transmits at about 2.6 and \SI{2.85}{GHz} but blocks at \SI{2.73}{GHz}. The S state transmits at \SI{2.73}{GHz}, blocks near \SI{2.84}{GHz}, and reduces transmission at \SI{2.6}{GHz} to about half of the vortex-state value. The $S_{21}$ amplitude ratio between the transmitting and blocking states is about 8 at \SI{2.73}{GHz} and about 10 at \SI{2.84}{GHz}, i.e., \SIrange{18}{20}{dB}. A single device at fixed bias thus acts as a two-state filter whose passband shifts by about \SI{110}{MHz} upon texture switching. The simulated spectra reproduce the pass and stop bands of both states [Fig.~\ref{fig:fig2}(f)], confirming that the nanodisk texture underlies the change in transmission.

\begin{figure}[ht]
\centering
\includegraphics[width=\textwidth]{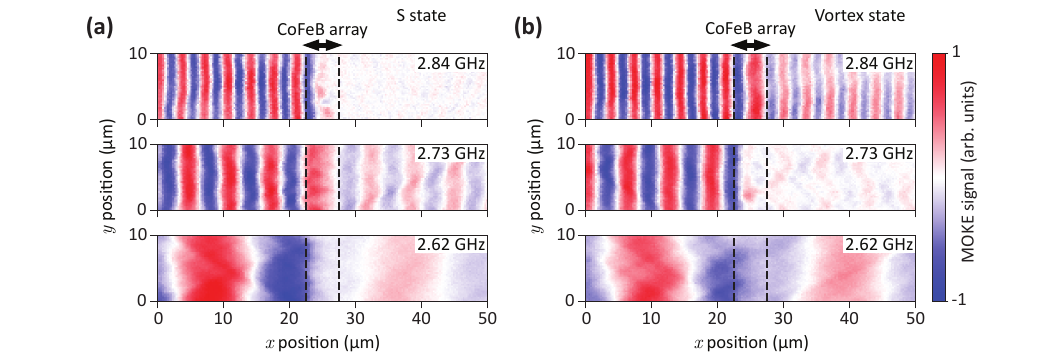}
\caption{\label{fig:fig3}Real-space imaging of texture-selective spin-wave filtering. SNS-MOKE maps of the out-of-plane dynamic magnetization at \SI{36}{mT} with the nanodisks in (a) the S state and (b) the vortex state, recorded at 2.62, 2.73, and \SI{2.84}{GHz}. Spin waves propagate along $+x$ from an antenna to the left of the field of view. Dashed lines mark the nanodisk array. At \SI{2.62}{GHz}, both states transmit; at \SI{2.73}{GHz}, only the S state transmits; at \SI{2.84}{GHz}, only the vortex state transmits.}
\end{figure}

SNS-MOKE imaging confirms this complementary filtering in real space (Fig.~\ref{fig:fig3}). At \SI{2.62}{GHz}, spin waves cross the array in both states with moderate attenuation. At \SI{2.73}{GHz}, wavefronts continue behind the array in the S state but are almost fully suppressed in the vortex state. At \SI{2.84}{GHz}, the behavior is reversed. Because the maps are recorded on the same device at the same field, they exclude geometric or field-related artifacts and identify the nanodisk texture as the only switching variable. The phase-resolved images also show that transmitted spin waves remain coherent in both states.

\begin{figure}[ht]
\centering
\includegraphics[width=\textwidth]{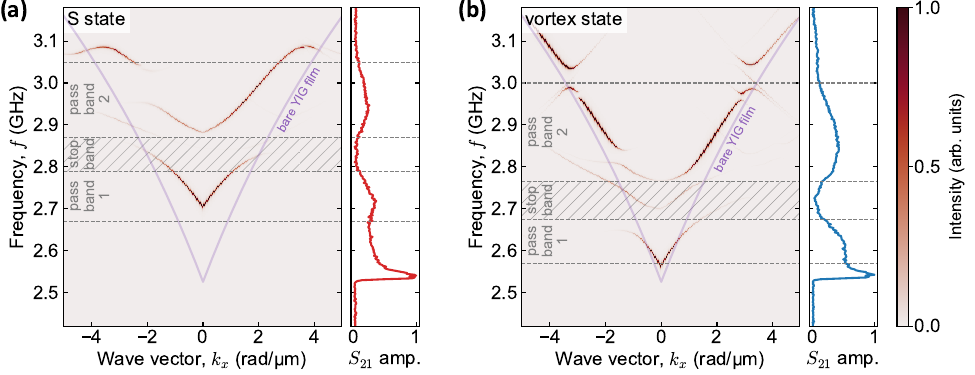}
\caption{\label{fig:fig4}Texture-dependent band structure. Left: calculated dispersion along $k_x$ at \SI{36}{mT} with the nanodisks in (a) the S state and (b) the vortex state. Color encodes the modal intensity; light purple lines mark the dispersion relation of the bare YIG film; pass and stop bands are highlighted. Right: measured $S_{21}$ spectra at \SI{36}{mT} for the S state (red) and vortex state (blue) on the same frequency axis.}
\end{figure}

The calculated band structures of the YIG/CoFeB magnonic crystal in the S and vortex states (Fig.~\ref{fig:fig4}) link the complementary filtering to the texture-dependent modulation strength. In the vortex state [Fig.~\ref{fig:fig4}(b)], the crystal is in a weak-modulation regime: the fundamental mode emerges just above the bare-film FMR frequency and hybridizes with a weakly dispersive second-order IPTS mode near \SI{2.7}{GHz}. This anticrossing coincides with the measured stop band at \SI{2.73}{GHz}, while the dispersive bands near 2.6 and \SI{2.85}{GHz} carry high modal intensity, matching the passbands. In the S state [Fig.~\ref{fig:fig4}(a)], the much stronger effective-field imprint reconstructs the band structure. Enlarged anticrossings erase the regular pattern of folded branches, and the fundamental mode is upshifted by about \SI{0.2}{GHz} relative to the bare film. A dispersive, high-intensity band now crosses the \SI{2.7}{GHz} window, whereas the 2.8--\SI{2.85}{GHz} range falls into the hybridization gap between the fundamental and second-order IPTS modes, consistent with the measured spectrum. The hybridization mechanism of Ref.~\citenum{Hyun_2026} thus operates in both states, but the texture sets the coupling strength and, hence, the gap frequencies.

These results distinguish the YIG/CoFeB nanodisk crystal from other reconfigurable magnonic systems. In artificial spin(-vortex) ices, texture switching alters local resonances confined to lossy metallic elements~\cite{Gartside_2021,Gartside_2022}. In magnonic Fabry--P\'erot resonators, switching uniformly magnetized nanostripes programs the spin-wave amplitude and phase in a one-dimensional geometry~\cite{Qin_2021FP,Lutsenko_2025}. Here, spin waves propagate in low-damping YIG, while the nanodisk array acts as a texture-programmable, non-contacting gate. The relevant degree of freedom is the topology of the disk texture, which changes the static stray field and the dynamic dipolar coupling simultaneously. Moreover, an array of only eight unit cells along $x$ already yields a switching contrast close to one order of magnitude, consistent with gaps that arise from hybridization with transverse standing modes rather than from Bragg scattering~\cite{Hyun_2026}.

In summary, the internal spin texture of CoFeB nanodisks dipolarly coupled to a YIG film provides a geometry-independent control parameter for spin-wave transport that is retained at constant bias field. The S and vortex states, accessible at the same field through hysteretic reversal, imprint effective-field landscapes that differ in strength by nearly an order of magnitude. Switching between them reconfigures the hybridization gaps and yields complementary transmission spectra with an amplitude contrast of about one order of magnitude, as confirmed by spin-wave spectroscopy, phase-resolved imaging, and simulations. Texture-programmable hybrid magnonic crystals extend geometry-defined YIG/nanodisk systems toward reprogrammable filters, magnonic memories, and spin-wave-based neuromorphic hardware.

\section*{Acknowledgments}
This project has received funding from the European Union's Horizon Europe research and innovation program under Grant Agreement No.~101070347-MANNGA. However, views and opinions expressed are those of the authors only and do not necessarily reflect those of the European Union or the European Health and Digital Executive Agency (HADEA). Neither the European Union nor the granting authority can be held responsible for them. The project also received funding from the Jane and Aatos Erkko Foundation and the Technology Industries of Finland Centennial Foundation through the Future Makers funding program, the Research Council of Finland (Project Nos.~357211 and 359125), and the National Science Center of Poland (OPUS-LAP Grant No.~2020/39/I/ST3/02413). We acknowledge the provision of facilities by Aalto University at the OtaNano-Nanomicroscopy Center (Aalto-NMC) and the computational resources provided by the Aalto Science-IT project. Krzysztof Szulc acknowledges the support by Project No. CZ.02.01.01/00/22008/0004594 (TERAFIT). Mateusz Zelent acknowledges funding from the European Union's Framework Programme for Research and Innovation, HORIZON-MSCA-2024-PF-01, under the Marie Skłodowska-Curie Grant Agreement, Project 101208951 – CNMA and Poznan Supercomputing and Networking Center (Grant No. PL0095-01 and PL0095-02).

\bibliographystyle{unsrtnat}
\bibliography{main_references}

\end{document}